# FROM PROJECTIVE PLANES TO SYMMETRIC DESIGNS: REGULAR *K*-GEODETIC GRAPHS VIA CLIQUE-EXPANSION OF FLAG GRAPHS

**Frasser C.E.**
*Ph.D. in Engineering Sciences, Odessa National Polytechnic University, Ukraine*

**Abstract**

We construct a new family of regular $K$-geodetic graphs by translating a projective-plane flag-graph construction into the combinatorial framework of symmetric designs. Starting from the incidence-based flag graph of a finite symmetric design with index one, equivalently, a finite projective plane, we apply a clique-expansion operation that replaces each point vertex with a complete graph on $K$ vertices while preserving its incidences with the flags. We prove that the resulting graph is connected and regular of diameter four, and we establish closed-form expressions for its degree, order, and size. Our main contribution is an exact geodesic-lifting theorem showing that the shortest-path multiplicity introduced by the expansion is determined by the number of internal point vertices along the corresponding geodesic in the base flag graph. Because every such geodesic contains at most one internal point vertex, the expanded graph has maximum geodesic multiplicity exactly $K$, producing regular geodetic, bigeodetic, and trigeodetic graphs for $K = 1, 2, 3$.

## 1. Introduction

### 1.1. Geodetic graphs and the classification problem

Let $G = (V, E)$ be a finite, connected, simple graph. The *distance* between two vertices $x, y \in V$, denoted by $d_G(x, y)$, is the length of a shortest path between $x$ and $y$ in $G$. A *geodesic* between $x, y$ is precisely the path of minimum possible length connecting them. A graph is called *geodetic* if every pair of distinct vertices has a unique shortest path (geodesic). The natural generalization of this property is the concept of a $K$-*geodetic* graph.

**Definition 1.1.** A connected graph $G$ is called $K$-geodetic if every pair of distinct vertices is connected by at most $K$ distinct geodesics.

The principal cases are:

$K = 1$: geodetic graphs,
$K = 2$: *bigeodetic* graphs,
$K = 3$: *trigeodetic* graphs.

By definition, this forms a nested hierarchy: every geodetic graph is also bigeodetic and trigeodetic, and every bigeodetic graph is trigeodetic. More generally, every $K$-geodetic graph is $(K + 1)$-geodetic for all integers $K \geq 1$.

The classifications of $K$-geodetic graphs remain an open problem. In particular, constructing infinite families with prescribed geodesic multiplicity is an important step toward understanding the structural conditions that determine these graphs.

Article [2] develops a construction-oriented framework based on BIBDs, emphasizing the usefulness of their predetermined incidence parameters in generating graphs with controlled geodesic properties. The subsequent classification framework in [3] further motivates the investigation of combinatorial designs in conjunction with distance-regularity and algebraic graph theory. The present paper develops a specific construction within this framework: a systematic extension of the point-flag graph associated with a projective-plane design.

## 1.2. The connection between flag graphs and BIBDs

A BIBD is a triple $\mathcal{D} = (\mathcal{P}, \mathcal{B}, \mathcal{I})$, where:

- $\mathcal{P}$ is a finite set of points;
- $\mathcal{B}$ is a finite collection of blocks;
- $\mathcal{I} \subseteq \mathcal{P} \times \mathcal{B}$ is an incidence relation.

We write the parameters as $\mathcal{D} = (v, b, r, k, \lambda)$. The conditions are often summarized as

$$2 - (v, k, \lambda),$$

where $v, k, \lambda$ determine the design and $b, r$ are derived parameters.

A $2 - (v, k, \lambda)$ BIBD satisfies:

1. Every block contains exactly $k$ points.
2. Every pair of distinct points belongs to exactly $\lambda$ blocks.
3. Every point belongs to exactly $r$ blocks.

The fundamental counting identity is $r(k - 1) = \lambda(v - 1)$. The total number of blocks is determined by $bk = vr$. For the construction considered here, we restrict attention to symmetric BIBDs with $v = b$, $r = k$, $\lambda = 1$. The design parameters consequently satisfy $v = k(k - 1) + 1$. These are precisely the parameters of a projective plane of order $q = k - 1$.

This identification is fundamental. It means that the geometric uniqueness properties of projective planes can be expressed entirely through the axioms of symmetric BIBDs with $\lambda = 1$.

In particular:

- Any two distinct points determine exactly one block.

- Any two distinct blocks intersect in exactly one point.
- Every point belongs to exactly $k$ blocks.
- Every block contains exactly $k$ points.

The last two properties ensure the regularity of the incidence-based graph constructions developed below.

### 1.3. The flag graph as the $K = 1$ construction

Article [1] introduced the point-flag graph $G_1$ associated with finite incidence geometries in its investigation of geodetic graphs.

For a projective plane, its vertices consist of two types of objects:

$$V(G_1) = \mathcal{P} \cup \mathcal{F},$$

where

$$\mathcal{F} = \{(p, B) : p \in B, p \in \mathcal{P}, B \in \mathcal{B}\}$$

is the set of incident point-block flags. Two types of adjacency are introduced:

1. A point $p$ is adjacent to every flag $(p, B)$ containing it.
2. Two flags $(p, B)$ and $(r, B)$ are adjacent whenever $p \neq r$ and both belong to the same block $B$.

As an example, consider the projective plane of order 2, $PG(2,2)$, commonly known as the Fano plane, which is a symmetric 2-design with parameters $(v, b, r, k, \lambda) = (7, 7, 3, 3, 1)$. Let its point set be $\mathcal{P} = \{x_1, x_2, x_3, x_4, x_5, x_6, x_7\}$ and its block (line) set be

$$\mathcal{B} = \{B_1, B_2, B_3, B_4, B_5, B_6, B_7\},$$

where

$$B_1 = \{x_1, x_2, x_4\}, B_2 = \{x_2, x_3, x_5\},$$

$$B_3 = \{x_3, x_4, x_6\}, B_4 = \{x_4, x_5, x_7\},$$

$$B_5 = \{x_1, x_5, x_6\}, B_6 = \{x_2, x_6, x_7\},$$

$$B_7 = \{x_1, x_3, x_7\}.$$

To construct its flag graph, begin with seven vertex-disjoint induced stars $\mathcal{K}_{1,3}$, each consisting of a center point vertex $x_i \in \mathcal{P}$ adjacent to its three point-block flags $(x_i, B_j) \in \mathcal{I}$, with vertex sets given by

$$\{x_1, (x_1, B_1), (x_1, B_5), (x_1, B_7)\}, \qquad \{x_2, (x_2, B_1), (x_2, B_2), (x_2, B_6)\},$$

$$\{x_3, (x_3, B_2), (x_3, B_3), (x_3, B_7)\}, \qquad \{x_4, (x_4, B_1), (x_4, B_3), (x_4, B_4)\},$$

$$\{x_5, (x_5, B_2), (x_5, B_4), (x_5, B_5)\}, \qquad \{x_6, (x_6, B_3), (x_6, B_5), (x_6, B_6)\},$$

$$\{x_7, (x_7, B_4), (x_7, B_6), (x_7, B_7)\}.$$

Finally, add an edge between any two distinct flags $(x_i, B_j)$ and $(x_{i'}, B_j)$ that share a common block $B_j$, thereby inducing seven vertex-disjoint complete graphs $\mathcal{K}_3$ on the flag vertices. The resulting 28-vertex cubic graph is the flag graph of the Fano plane.

Consequently, the flags associated with each block induce a complete graph $\mathcal{K}_k$. This graph is not the Levi graph of the design. It is a different incidence-based graph in which the block incidence classes become complete subgraphs. [1] established the geodeticity and diameter-four property of the projective-plane flag graph.

This result provides the starting point for the present construction. The important observation is that the flag graph is exactly the $K = 1$ member of the family developed here. The subsequent construction does not replace its incidence structure. Instead, it modifies the point vertices while preserving the block-flag cliques $\mathcal{K}_k$.

### 1.4. The proposed BIBD-based generalization

Let $\mathcal{D} = (\mathcal{P}, \mathcal{B}, \mathcal{I})$ be a symmetric $2 - (v, k, 1)$ BIBD. For a positive integer $K$, replace every point $p \in \mathcal{P}$ with a complete graph $C_p \cong \mathcal{K}_K$. Every vertex of $C_p$ is connected to all flags corresponding to the blocks containing $p$. The block-flag cliques are retained without modification. This produces a graph denoted by $G_K(\mathcal{D})$. The construction introduces a controlled multiplicity of geodesics: whenever a shortest path in the original flag graph passes internally through a point vertex, that point can be replaced by any one of the $K$ vertices in its associated clique. The central question is whether this modification produces a regular $K$-geodetic graph without introducing additional shortest paths. We answer this question affirmatively.

### 1.5. Main contributions

The principal results of this paper are:

1. We express the flag graph construction directly in the language of symmetric BIBDs.
2. We establish an explicit description of all geodesics in the original incidence-based graph.
3. We prove a geodesic-lifting theorem for clique expansions of point vertices in the original flag graph.
4. We establish that the resulting graph is regular of degree $k + K - 1$.
5. We derive exact expressions for its order and size.
6. We prove that its diameter is four and its maximum geodesic multiplicity is exactly $K$.
7. We obtain regular bigeodetic and trigeodetic families by taking $K = 2$ and $K = 3$.

The construction therefore provides a systematic connection between the algebraic parameters of symmetric BIBDs and the metric properties of regular $K$-geodetic graphs.

## 2. Symmetric BIBDs and the associated flag graph

### 2.1. Definition and fundamental properties of the design

Let $\mathcal{D} = (\mathcal{P}, \mathcal{B}, \mathcal{I})$ be a symmetric BIBD with parameters $2 - (v, k, 1)$. We assume $k \geq 3$, so that the corresponding projective plane has order at least two. The design parameters are

$$v = b = k^2 - k + 1, \quad r = k, \quad \lambda = 1.$$

The incidence relation is written $p \in B$ whenever the point $p$ belongs to the block $B$. The following properties will be used throughout the paper.

**Lemma 2.1.** (*Fundamental incidence properties*) For every symmetric $2 - (v, k, 1)$ BIBD:

(i) Every two distinct points belong to exactly one common block.
(ii) Every two distinct blocks intersect in exactly one point.
(iii) Every point belongs to exactly $k$ blocks.
(iv) Every block contains exactly $k$ points.

*Proof.* Properties (i), (iii), and (iv) follow directly from the definition and parameters of the BIBD. We establish (ii). Let $B_1, B_2 \in \mathcal{B}$ be two distinct blocks, and let $s = |B_1 \cap B_2|$ be the number of points in their intersection. We show $s = 1$ by proving $s \leq 1$ and $s \geq 1$.

(*Upper bound*: $s \leq 1$) Suppose by contradiction that $s \geq 2$, then there exist at least two distinct points $x, y \in B_1 \cap B_2$. This means the pair $\{x, y\}$ is contained in both $B_1$ and $B_2$, contradicting property (i). Thus, $s \leq 1$.

(*Lower bound*: $s \geq 1$) Fix a block $B_1 \in \mathcal{B}$. By property (iv), $B_1$ contains $k$ points. By property (iii), each of these $k$ points belongs to a total of $k$ blocks, namely, $B_1$ itself and $k - 1$ other blocks. Let $\mathcal{S}$ be the set of all blocks other than $B_1$ that intersect $B_1$ in at least one point. Since we just showed that no block other than $B_1$ can share more than one point with $B_1$, the sets of $k - 1$ other blocks associated with each of the $k$ points in $B_1$ must be pairwise disjoint. Therefore, the total number of blocks other than $B_1$ that intersect $B_1$ is

$$|\mathcal{S}| = k(k - 1).$$

Next, as was established in Section 1.2, $v = k(k - 1) + 1$. Because the design is symmetric $(b = v)$, the total number of blocks in $\mathcal{B}$ is $b = k(k - 1) + 1$. Excluding $B_1$ itself, there are exactly $b - 1 = k(k - 1)$ other blocks in the entire design. Since $|\mathcal{S}| = k(k - 1)$, every block $B_2 \neq B_1$ must belong to $\mathcal{S}$, meaning $|B_1 \cap B_2| \geq 1$. Combining $s \leq 1$ and $s \geq 1$, we conclude that $|B_1 \cap B_2| = 1$ for any two distinct blocks. □

**Remark 2.1.** The two uniqueness properties in parts (i) and (ii) are the combinatorial equivalents of the two principal incidence axioms of a projective plane. They are the essential ingredients in the geodesic proofs below.

## 2.2. The set of flags

The flag set of the design is defined by

$$\mathcal{F} = \{(p, B) \in \mathcal{P} \times \mathcal{B} : p \in B\}.$$

A flag represents an incident point-block pair. Since every point belongs to $k$ blocks, $|\mathcal{F}| = vk$. The flag set is therefore completely determined by the BIBD parameters.

We distinguish three types of objects:

- Points $p \in \mathcal{P}$.
- Blocks $B \in \mathcal{B}$.
- Flags $(p, B) \in \mathcal{F}$.

The graph construction will use points and flags as vertices, while blocks will determine the complete subgraphs induced by their flags.

## 2.3. Definition of the BIBD flag graph

**Definition 2.2.** (*BIBD flag graph*) The flag graph associated with $\mathcal{D}$, denoted by $G_1(\mathcal{D})$, has vertex set $V(G_1) = \mathcal{P} \sqcup \mathcal{F}$. Its adjacency relation is defined as follows.

**Type I: Point-flag incidence adjacency.**

A point $p$ is adjacent to a flag $(p, B)$ whenever $p \in B$.

**Type II: Block-flag adjacency.**

Two distinct flags $(p, B)$ and $(r, B)$ are adjacent whenever they correspond to the same block $B$. No other adjacencies are permitted. Consequently, each block $B$ determines a complete subgraph

$$\mathcal{F}_B = \{(p, B) : p \in B\} \cong \mathcal{K}_k.$$

The collection of these block-cliques retains the complete incidence information of the original design.

## 2.4. Order and degrees of the flag graph

**Proposition 2.3.** The BIBD flag graph $G_1(\mathcal{D})$ has $|V(G_1)| = v(k + 1)$ vertices and is regular of degree $\deg(G_1) = k$.

*Proof.* The vertex set consists of $v$ point vertices and $vk$ flag vertices. Therefore,

$$|V(G_1)| = v + vk = v(k + 1).$$

Consider first a point vertex $p$. Since $p$ belongs to exactly $k$ blocks, it is adjacent to exactly $k$ flags:

$$(p, B_1), \ldots, (p, B_k).$$

Thus, $\deg_{G_1}(p) = k$. Now consider a flag vertex $(p, B)$. It is adjacent to:

- The point vertex $p$.
- The other $k - 1$ flags associated with block $B$.

Hence, $\deg_{G_1}(p, B) = 1 + (k - 1) = k$. Every vertex consequently has degree $k$, proving regularity. □

## 2.5. The geodetic property of the BIBD flag graph

The central property of the original flag graph is that every pair of vertices has a unique geodesic. We establish this through a complete classification of the possible vertex pairs.

**Theorem 2.4.** (*Geodeticity of the symmetric-BIBD flag graph*) Let $\mathcal{D}$ be a symmetric $2 - (v, k, 1)$ BIBD with $k \geq 3$. Then $G_1(\mathcal{D})$ is geodetic and has diameter exactly four. Furthermore, every geodesic contains at most one point vertex as an internal vertex.

*Proof.* We distinguish three cases.

### Case 1. Two distinct point vertices

Let $p, r \in \mathcal{P}$ with $p \neq r$. By the BIBD property $\lambda = 1$, there exists exactly one block $B$ containing both points. Thus, the path $p - (p, B) - (r, B) - r$ has length three. We show that it is the unique geodesic. A point vertex is adjacent only to flags containing that point. Therefore, a path from $p$ to $r$ must leave $p$ through a flag associated with a block containing $p$. To reach $r$ through block-flag adjacency, the path must use a block containing both $p$ and $r$. There is exactly one such block, namely $B$. No path of length one or two can connect two distinct point vertices because point vertices are not adjacent to one another and there are no point vertices adjacent directly to two distinct points. Consequently, $d_{G_1}(p, r) = 3$, and the displayed path is unique.

### Case 2. A point vertex and a flag vertex

Let $p \in \mathcal{P}$ and let $(r, B) \in \mathcal{F}$. If $p = r$, then the two vertices are adjacent, and their unique geodesic has length one. Suppose now that $p \neq r$. We distinguish two subcases.

**Subcase 2.1.** The point $p$ belongs to block $B$. The path $p - (p, B) - (r, B)$ has length two. Its uniqueness follows from the fact that $p$ and $r$ belong to exactly one common block, which in this case is $B$. Thus, $d_{G_1}\big(p, (r, B)\big) = 2$.

**Subcase 2.2.** The point $p$ does not belong to block $B$. By the BIBD property, there is exactly one block $C$ containing both $p$ and $r$. The path $p - (p, C) - (r, C) - r - (r, B)$ has length four. We show that no shorter path exists. The first step from $p$ must lead to a flag associated with a block containing $p$. The last step into $(r, B)$, if it comes from a point vertex, must pass through $r$; if it comes from a flag vertex, that flag must belong to $B$. Since $p \notin B$, a shorter connection would require a block containing both $p$ and $r$ and another incidence transition that bypasses the point $r$. Such a transition is impossible because distinct block-cliques are connected only through their common point vertices. The unique common block $C$ therefore determines the only shortest path. Hence, $d_{G_1}\big(p, (r, B)\big) = 4$

### Case 3. Two distinct flag vertices

Let $(p, B)$, $(r, C)$ be distinct flags. There are several possibilities.

**Subcase 3.1.** The two flags belong to the same block. If $B = C$, then the flags are adjacent by definition. Their unique geodesic has length one.

**Subcase 3.2.** The flags have the same point. Suppose $p = r$ and $B \neq C$. The unique shortest path is $(p, B) - p - (p, C)$. Its length is two. There is no alternative path of length two because the only point vertex adjacent to both flags is their common point $p$. Indeed, a second common point would have to belong to both blocks $B$ and $C$, contradicting the uniqueness of their intersection.

**Subcase 3.3.** Distinct points and distinct blocks, with $p \in C$. Suppose $p \neq r$, $B \neq C$, and $p \in C$. Then $(p, B) - p - (p, C) - (r, C)$ is a path of length three. It is the unique shortest path because the common point $p$ is the only point through which the two block-cliques can be connected without an additional incidence transition.

**Subcase 3.4.** Distinct points and distinct blocks, with $r \in B$. The symmetric argument gives the unique path $(p, B) - (r, B) - r - (r, C)$ also of length three. The two situations in Subcases 3.3 and 3.4 cannot occur simultaneously. If they did, the distinct blocks $B, C$ would contain both $p$ and $r$, contradicting $\lambda = 1$.

**Subcase 3.5.** Neither point belongs to the other flag’s block. Suppose $p \notin C$, $r \notin B$. Let $x = B \cap C$. By Lemma 2.1, there is exactly one such point. Furthermore, $x \neq p$, $x \neq r$. The path $(p, B) - (x, B) - x - (x, C) - (r, C)$ has length four. We prove uniqueness. Any path from the flag $(p, B)$ to the flag $(r, C)$ must transfer from the block-clique associated with $B$ to the block-clique associated with $C$. Such a transfer must occur through a point incident with both blocks. There is exactly one such point, namely $x$. The two corresponding flags are therefore uniquely determined: $(x, B)$, $(x, C)$. Consequently, the displayed path is the unique shortest path.

### Conclusion of the geodesic classification

All possible vertex pairs have now been considered. In every case, the shortest path is unique. Therefore, $G_1(\mathcal{D})$ is geodetic. Moreover, every listed geodesic contains at most one internal point vertex. Finally, the generic configuration in Subcase 3.5 produces a geodesic of length four. Such a configuration exists because $k \geq 3$: choose two distinct blocks $B, C$, their unique intersection point $x$, a point $p \in B \setminus \{x\}$, and a point $r \in C \setminus \{x\}$. Thus, $\mathrm{diam}(G_1) = 4$. This completes the proof. $\square$

**Remark 2.2.** The significance of Theorem 2.4 is not merely that the original graph is geodetic. Its stronger property—that every geodesic contains at most one internal point vertex—is precisely what makes the subsequent clique expansion possible without exceeding the prescribed geodesic multiplicity.

## 3. The BIBD clique-expansion construction

### 3.1. Definition of the expanded point classes

Let $\mathcal{D} = (\mathcal{P}, \mathcal{B}, \mathcal{I})$ be a symmetric $2 - (v, k, 1)$ BIBD. Let $K \geq 1$ be a positive integer. For every point $p \in \mathcal{P}$, introduce a set

$$C_p = \{p^{(1)}, p^{(2)}, \ldots, p^{(K)}\}.$$

We require that $C_p \cong \mathcal{K}_K$. Thus, every pair of distinct vertices belonging to the same class $C_p$ is adjacent. The classes associated with different points are disjoint: $C_p \cap C_r = \emptyset$ whenever $p \neq r$. The collection of expanded point classes is $C = \{C_p : p \in \mathcal{P}\}$. Each class contains exactly $K$ vertices.

### 3.2. Definition of the expanded BIBD flag graph

**Definition 3.1.** (*The K-expanded BIBD flag graph*) The graph $G_K(\mathcal{D})$ has vertex set

$$V(G_K) = \left(\bigcup_{p \in \mathcal{P}} C_p\right) \sqcup \mathcal{F}.$$

Its edges belong to three disjoint classes.

**Class I: Internal point-class edges.**

For every point $p$, all vertices of $C_p$ are mutually adjacent. Hence, $G_K[C_p] \cong \mathcal{K}_K$.

**Class II: Expanded point-flag incidence edges.**

For every incident point-block pair $p \in B$, every vertex in $C_p$ is adjacent to the flag $(p, B)$. Thus,

$$p^{(i)} \sim (p, B), \ 1 \leq i \leq K.$$

**Class III: Block-flag edges.**

For every block $B$, the flags associated with $B$ induce a complete graph: $G_K[\mathcal{F}_B] \cong \mathcal{K}_k$. No other edges are permitted.

The original BIBD incidence structure is therefore preserved, except that every point is represented by a complete graph of order $K$.

## 3.3. The contraction mapping

The central mathematical device is a projection from the expanded graph to the original flag graph. Define

$$\pi: V(G_K) \longrightarrow V(G_1)$$

by $\pi\left(p^{(i)}\right) = p$ for every $p \in \mathcal{P}$ and $1 \leq i \leq K$, and $\pi\left((p, B)\right) = (p, B)$ for every flag.

The mapping $\pi$ contracts every expanded point class to its original point vertex. It leaves the flag vertices unchanged. Edges within an expanded point class are contracted to a single vertex. All other edges map to the edges of the original flag graph. This projection provides a rigorous way to compare distances in the two graphs.

## 3.4. Path-lifting theorem

**Theorem 3.2.** (*Geodesic lifting under BIBD clique expansion*) Let $\mathcal{D}$ be a symmetric $2-(v, k, 1)$ BIBD, and let $G_1$ be its geodetic flag graph. For $K \geq 1$, construct $G_K(\mathcal{D})$ by replacing every point vertex with a clique $\mathcal{K}_K$. Then, for any two vertices $u, w \in V(G_K)$ belonging to distinct fibers of $\pi$ (that is, vertices separated by $\pi$), we have

$$d_{G_K}(u, w) = d_{G_1}\left(\pi(u), \pi(w)\right).$$

Furthermore:

1. If the unique geodesic between $\pi(u)$ and $\pi(w)$ contains no internal point vertex, then $u, w$ have exactly one geodesic in $G_K$.

2. If that geodesic contains one internal point vertex, then $u, w$ have exactly $K$ geodesics in $G_K$.

Consequently, every pair belonging to distinct fibers has at most $K$ geodesics.

*Proof.* We divide the proof into four stages.

**Stage 1. Projection gives a lower bound on distance**

Consider any path

$$P = (u = z_0, z_1, \ldots, z_m = w)$$

in $G_K$. Apply the projection $\pi$ to every vertex. If two consecutive vertices belong to the same expanded point class, their images coincide. Such a transition disappears under projection. Any other edge transforms into an edge of the original flag graph. After deleting consecutive repetitions, we obtain a walk in $G_1$ connecting $\pi(u)$ and $\pi(w)$. The resulting walk has length at most $m$. Therefore, $d_{G_1}(\pi(u), \pi(w)) \leq m$. Since this holds for every path connecting $u, w$,

$$d_{G_1}(\pi(u), \pi(w)) \leq d_{G_K}(u, w)$$

**Stage 2. Lifting the original geodesic gives the reverse inequality**

Let $Q = (x_0, x_1, \ldots, x_d)$ be the unique geodesic in $G_1$ between $x_0 = \pi(u)$, $x_d = \pi(w)$. By Theorem 2.4, the path $Q$ contains at most one internal point vertex. Every internal point vertex $p$ can therefore be replaced by any one of the $K$ vertices in $C_p$. All such replacements are valid because every vertex in $C_p$ is adjacent to every flag corresponding to a block containing $p$. If an endpoint is a point vertex in the original graph, its corresponding expanded vertex is already specified by $u$ or $w$. Thus, endpoint choices are fixed. Consequently, the original geodesic can always be lifted to a path of the same length $d$. Hence, $d_{G_K}(u, w) \leq d_{G_1}(\pi(u), \pi(w))$. Combining this with Stage 1 gives $d_{G_K}(u, w) = d_{G_1}(\pi(u), \pi(w))$.

**Stage 3. Every shortest path in the expanded graph must be a lift of the original geodesic**

Suppose that a geodesic in $G_K$ contains an edge joining two vertices of the same expanded point class. Under projection, that edge disappears. The projected walk would consequently have length strictly smaller than the length of the expanded geodesic. But the distance equality established in Stage 2 shows that the projected walk cannot be shorter than the distance between the corresponding original vertices. This is a contradiction. Therefore, no geodesic between distinct fibers can use an internal point-class edge. Every shortest path in the expanded graph must consequently project to a shortest path in the original flag graph. Since the original flag graph is geodetic, this projected path must be the unique geodesic $Q$.

**Stage 4. Counting the lifted geodesics**

There are two possibilities.

**Possibility A: No internal point vertex.**

If the original geodesic contains no internal point vertex, all its vertices have uniquely determined lifts. Therefore, exactly one geodesic exists in the expanded graph.

**Possibility B: One internal point vertex.**

Suppose the original geodesic contains exactly one internal point vertex $p$. The lifted geodesic can pass through any of the $K$ vertices of $C_p$. Each choice produces a valid path because every vertex in $C_p$ is adjacent to both neighboring flags on the original geodesic. The resulting paths are distinct. Conversely, Stage 3 establishes that every geodesic in the expanded graph must arise from one of these choices. Therefore, there are exactly $K$ geodesics. We conclude that the number of geodesics between any two vertices belonging to distinct fibers is either one or $K$. In particular, it never exceeds $K$. This completes the proof. □

**Remark 3.1.** Theorem 3.2 is the principal mechanism behind the entire construction. The BIBD determines the unique original geodesic, while the expansion parameter $K$ determines the number of possible lifts through an internal point class. The multiplicity is therefore controlled independently of the block size $k$.

## 4. Main theorem: regular $K$-geodetic graphs from symmetric BIBDs

### 4.1. Structural and numerical properties

We now establish the principal result.

**Theorem 4.1.** (*Regular K-geodetic graphs from symmetric BIBDs*) Let $\mathcal{D} = (\mathcal{P}, \mathcal{B}, \mathcal{I})$ be a symmetric BIBD with parameters

$$2 - (v, k, 1), \quad v = b = k^2 - k + 1, \quad r = k,$$

where $k \geq 3$. Let $G_K(\mathcal{D})$ be the expanded BIBD flag graph obtained by replacing each point vertex with a clique $\mathcal{K}_K$, for an arbitrary integer $K \geq 1$. Then the following properties hold.

**(i) Order**

$$|V(G_K)| = v(k + K).$$

**(ii) Regularity**

$$\deg_{G_K}(z) = k + K - 1$$

for every vertex $z$.

**(iii) Size**

$$|E(G_K)| = \frac{v(k+K)(k+K-1)}{2}.$$

**(iv) Diameter**

$$\operatorname{diam}(G_K) = 4.$$

### (v) Geodesic multiplicity

Every pair of distinct nonadjacent vertices is connected by at most $K$ geodesics, and at least one such pair is connected by exactly $K$ geodesics. Therefore,

$$\mu(G_K) = K,$$

where $\mu(G_K)$ denotes the maximum number of geodesics between distinct nonadjacent vertices. In particular, $G_K$ is $K$-geodetic.

*Proof.* We establish each assertion separately.

### Part (i): Number of vertices

The graph contains two classes of vertices. First, every point of the BIBD is replaced by a clique containing $K$ vertices. Since the design has $v$ points, the total number of expanded point vertices is $vK$. Second, the graph contains all the flags of the original design. Because every point belongs to exactly $k$ blocks, the number of flags is $|\mathcal{F}| = vr = vk$. Therefore, $|V(G_K)| = vK + vk$. Factoring gives $|V(G_K)| = v(k + K)$.

### Part (ii): Regularity

We consider the two types of vertices.

**Type A: Expanded point vertices.**

Let $p^{(i)} \in C_p$. This vertex is adjacent to:

1. The other $K - 1$ vertices of $C_p$.
2. The $k$ flags corresponding to the $k$ blocks containing $p$.

Consequently, $\deg(p^{(i)}) = (K - 1) + k$. Thus, $\deg(p^{(i)}) = k + K - 1$.

**Type B: Flag vertices.**

Consider a flag $(p, B)$. It is adjacent to:

1. All $K$ vertices of $C_p$.
2. The other $k - 1$ flags associated with block $B$.

Hence, $\deg(p, B) = K + (k - 1)$. Therefore, $\deg(p, B) = k + K - 1$. Both types of vertices have the same degree. It follows that $G_K$ is regular, with $\deg(G_K) = k + K - 1$.

## Part (iii): Number of edges

The edges belong to three disjoint classes.

**First class: Internal clique edges.**

There are $v$ expanded point classes, each containing $\binom{K}{2}$ edges. Thus, the number of internal clique edges is $E_1 = v\binom{K}{2}$.

**Second class: Point-flag incidence edges.**

Every flag is adjacent to all $K$ vertices of the corresponding expanded point class. Since there are $vk$ flags, $E_2 = Kvk$.

**Third class: Block-flag clique edges.**

There are $v$ blocks, and each block determines a clique $\mathcal{K}_k$. Therefore, $E_3 = v\binom{k}{2}$. Adding the three classes gives

$$|E(G_K)| = v\binom{K}{2} + Kvk + v\binom{k}{2}.$$

Factor out $v$:

$$|E(G_K)| = v\left[\frac{K(K-1)}{2} + Kk + \frac{k(k-1)}{2}\right].$$

Multiplying the expression inside the brackets by two,

$$2\left[\frac{K(K-1)}{2} + Kk + \frac{k(k-1)}{2}\right] = K^2 - K + 2Kk + k^2 - k.$$

Rearranging,

$$= K^2 + 2Kk + k^2 - K - k$$

Thus,

$$= (K + k)^2 - (K + k) = (K + k)[(K + k) - 1]$$

Consequently,

$$|E(G_K)| = \frac{v}{2}(K + k)[(K + k) - 1].$$

We obtain

$$|E(G_K)| = \frac{v(K+k)(K+k-1)}{2}.$$

This also agrees with the handshake lemma because the graph has $v(K + k)$ vertices and degree $k + K - 1$.

**Part (iv): Diameter**

By Theorem 2.4, the original flag graph has diameter four. Theorem 3.2 establishes that distances between vertices belonging to distinct fibers are preserved by the expansion. Vertices belonging to the same expanded point class are adjacent, so their distance is one. Therefore, every pair of vertices in the expanded graph has distance at most four: $\mathrm{diam}(G_K) \leq 4$. To prove equality, choose two distinct blocks $B, C$. Let $x = B \cap C$. By the symmetric BIBD property, $x$ is uniquely determined. Choose $p \in B \setminus \{x\},\ r \in C \setminus \{x\}$. Consider the two flags $(p, B), (r, C)$. Since $p \notin C, r \notin B$, their unique original geodesic has length four:

$$(p, B) - (x, B) - x - (x, C) - (r, C).$$

Theorem 3.2 shows that the distance is preserved by the expansion. Therefore,

$$d_{G_K}\big((p, B), (r, C)\big) = 4.$$

It follows that

$$\mathrm{diam}(G_K) = 4.$$

**Part (v): Exact geodesic multiplicity**

By Theorem 3.2, every pair of vertices belonging to distinct fibers has at most $K$ geodesics. Two distinct vertices in the same expanded point class are adjacent and therefore have exactly one shortest path. Consequently, $\mu(G_K) \leq K$. We now prove that this upper bound is attained. Choose a point $p \in \mathcal{P}$ and two distinct blocks $B, C$ containing $p$. Such blocks exist because $r = k \geq 3$. Consider the two distinct flags $(p, B), (p, C)$. In the original flag graph, their unique geodesic is

$$(p, B) - p - (p, C).$$

Its length is two, and its unique internal vertex is the point $p$. After expanding $p$ into $C_p \cong \mathcal{K}_K$, we obtain the $K$ distinct paths

$$(p, B) - p^{(i)} - (p, C), \quad i = 1, \ldots, K.$$

All these paths have length two. No shorter path exists because the two flags belong to different blocks and are not adjacent. Theorem 3.2 also ensures that there are no other geodesics. Hence, the number of shortest paths between these flags is exactly $K$. Therefore, $\mu(G_K) \geq K$. Combining the upper and lower bounds, $\mu(G_K) = K$. This proves that $G_K$ is $K$-geodetic and that the multiplicity bound is attained. All assertions of the theorem are established. □

## 4.2. Consequences for the three principal classes

Theorem 4.1 provides a unified construction for the three principal values of geodesic multiplicity.

**Corollary 4.2.** (*Geodetic case*) For $K = 1$, the expanded point classes are singletons, and $G_1(\mathcal{D})$ is precisely the original flag graph. Its parameters are $|V| = v(k + 1)$, $\deg = k$, $|E| = \frac{vk(k+1)}{2}$, $\text{diam} = 4$, $\mu = 1$.

Thus, the flag graph construction is the exact $K = 1$ member of the present family.

**Corollary 4.3.** (*Bigeodetic case*) For $K = 2$, each point is replaced by an edge $\mathcal{K}_2$. The resulting graph is regular and bigeodetic, with $|V| = v(k + 2)$, $\deg = k + 1$, $|E| = \frac{v(k+2)(k+1)}{2}$, $\text{diam} = 4$, $\mu = 2$.

**Corollary 4.4.** (*Trigeodetic case*) For $K = 3$, each point is replaced by a triangle $\mathcal{K}_3$. The resulting graph is regular and trigeodetic, with $|V| = v(k + 3)$, $\deg = k + 2$, $|E| = \frac{v(k+3)(k+2)}{2}$, $\text{diam} = 4$, $\mu = 3$. At least one pair of nonadjacent vertices has exactly three geodesics.

**Remark 4.1.** The parameter $k$ is inherited from the BIBD and determines the incidence structure. The parameter $K$ is introduced by the graph construction and determines geodesic multiplicity. Their mathematical roles are independent.

# 5. The trigeodetic construction in detail

We now specialize the general theorem to the case $K = 3$, which is the principal new construction of interest.

## 5.1. Replacing every design point with a triangle

Let $\mathcal{D} = (\mathcal{P}, \mathcal{B}, \mathcal{I})$ be a symmetric $2 - (v, k, 1)$ BIBD. For every point $p \in \mathcal{P}$, introduce

$$C_p = \{p^{(1)}, p^{(2)}, p^{(3)}\}.$$

The three vertices form a triangle: $C_p \cong \mathcal{K}_3$. The three vertices are all adjacent to the flags corresponding to the blocks containing $p$.

Thus, if $p \in B$, then

$$p^{(1)} \sim (p, B), \quad p^{(2)} \sim (p, B), \quad p^{(3)} \sim (p, B).$$

The original block-flag clique remains unchanged: $\mathcal{F}_B \cong \mathcal{K}_k$. The resulting graph is denoted by $G_3(\mathcal{D})$.

## 5.2. Why exactly three geodesics are produced

Consider a point $p$ and two distinct blocks $B, C$ containing it. The corresponding flags are

$$(p, B), \quad (p, C).$$

In the original flag graph, the unique geodesic is $(p, B) - p - (p, C)$. The point $p$ is now represented by three vertices. Therefore, the following paths are available:

$$P_1: (p, B) - p^{(1)} - (p, C),$$

$$P_2: (p, B) - p^{(2)} - (p, C),$$

$$P_3: (p, B) - p^{(3)} - (p, C).$$

Each path has length two. The endpoint flags are not adjacent because they belong to different blocks. Consequently, their distance is two, and all three paths are geodesics. No fourth geodesic can exist because the original flag graph has a unique geodesic and the only internal point class available in its lift is $C_p$, which contains exactly three vertices. Hence, the multiplicity is exactly three.

## 5.3. The diameter-four configuration

Choose distinct blocks $B, C$ and let $x = B \cap C$. Choose $p \in B \setminus \{x\},\ r \in C \setminus \{x\}$. The two flags

$$(p, B), \quad (r, C)$$

are connected in the original flag graph by the unique path $(p, B) - (x, B) - x - (x, C) - (r, C)$. After expanding $x$ into a triangle, three paths result:

$$P_1: (p, B) - (x, B) - x^{(1)} - (x, C) - (r, C),$$

$$P_2: (p, B) - (x, B) - x^{(2)} - (x, C) - (r, C),$$

$$P_3: (p, B) - (x, B) - x^{(3)} - (x, C) - (r, C).$$

All three have length four. They are distinct and are shortest paths because the original distance is preserved. This configuration simultaneously demonstrates two important properties:

1. The diameter of the graph is at least four.
2. The maximum geodesic multiplicity is at least three.

The general theorem establishes the corresponding upper bounds, so both values are exact.

### 5.4. Numerical example: the projective plane of order three

Consider the projective plane $PG(2,3)$. Its symmetric BIBD parameters are $2-(13,4,1)$. Thus, $v = b = 13$, $r = k = 4$, $\lambda = 1$.

There are 13 points and 13 blocks. Every block contains four points, and every point belongs to four blocks. The total number of flags is $|\mathcal{F}| = 13 \cdot 4 = 52$. For the trigeodetic construction $K = 3$, each of the 13 points is replaced by a triangle. Consequently, the number of expanded point vertices is $13 \cdot 3 = 39$. Adding the 52 flags gives $|V(G_3)| = 39 + 52 = 91$. The degree of every vertex is $\deg(G_3) = k + K - 1 = 4 + 3 - 1 = 6$. The edges are counted as follows.

| Edge class | Number of edges |
| --- | --- |
| Internal triangle edges | $13\binom{3}{2} = 39$ |
| Point-flag incidence edges | $3 \cdot 52 = 156$ |
| Block-flag clique edges | $13\binom{4}{2} = 78$ |
| **Total** | $273$ |

Therefore, $|E(G_3)| = 39 + 156 + 78 = 273$. The handshake identity confirms the result:

$$\frac{91 \cdot 6}{2} = 273.$$

We obtain the complete parameter set $|V| = 91$, $\deg = 6$, $|E| = 273$, $\text{diam} = 4$, $\mu = 3$. Thus, the triangle expansion of the $PG(2,3)$ flag graph is a 6-regular trigeodetic graph on 91 vertices.

**Important observation.** The example is not merely a numerical illustration. It demonstrates how a symmetric BIBD with completely predetermined parameters generates a regular graph whose maximum geodesic multiplicity is also predetermined.

## 6. Generalization, significance, and scope of the construction

### 6.1. The relationship between BIBD parameters and graph parameters

The principal advantage of the construction is that its graph parameters can be expressed entirely in terms of the parameters of the original symmetric BIBD and the expansion parameter $K$.

Recall that $v = k^2 - k + 1$.

The resulting graph has $n = v(k + K)$ vertices,

and degree $\deg = k + K - 1$.

Consequently, $n = v \cdot \deg + v = v(\deg + 1)$.

Its size is $m = \frac{v \cdot \deg \cdot (\deg + 1)}{2}$.

The maximum geodesic multiplicity is $\mu = K$.

This gives the following parameter correspondence.

| Mathematical property | Determining parameter |
| --- | --- |
| Number of points in the design | $v$ |
| Number of blocks | $b = v$ |
| Block size | $k$ |
| Replication number | $r = k$ |
| Pairwise point incidence | $\lambda = 1$ |
| Number of vertices per expanded point | $K$ |
| Degree of the resulting graph | $k + K - 1$ |
| Number of vertices of the graph | $v(k + K)$ |
| Maximum geodesic multiplicity | $K$ |
| Diameter | $4$ |

The important conclusion is that the BIBD parameters and the geodesic-multiplicity parameter have separate mathematical functions. The BIBD establishes the uniqueness of the original incidence connections, while the clique expansion determines the number of alternative shortest paths.

## 6.2. Why the construction works for every finite projective plane

The construction does not depend on the existence of a particular coordinate representation of a projective plane. It uses only the following properties:

*Every two points belong to exactly one block*;
*Every two blocks intersect in exactly one point*;
*Every point belongs to exactly* $k$ *blocks*;
*Every block contains exactly* $k$ *points*.

These are the defining incidence properties of a symmetric $2 - (v, k, 1)$ design. Consequently, the theorem applies to every finite projective plane of order $q = k - 1$, whether Desarguesian or non-Desarguesian. For every prime power $q$, the Desarguesian plane $PG(2, q)$ exists. Therefore, for every prime power $q \geq 2$, there is a symmetric BIBD with parameters

$$2 - (q^2 + q + 1, q + 1, 1).$$

Applying the construction produces an infinite family of regular $K$-geodetic graphs. For $K = 3$, this gives an infinite family of regular trigeodetic graphs.

### 6.3. The precise relationship with the flag graph construction

The construction developed in this paper should be understood as an extension of the flag graph one, rather than as an unrelated graph construction.

The relationship is expressed by

$$G_K(\mathcal{D}) = \text{the } K - c\text{lique expansion of } G_1(\mathcal{D}) \text{ on its point vertices.}$$

For $K = 1$, every expanded point class contains a single vertex. Therefore,

$$G_K(\mathcal{D})|_{K=1} = G_1(\mathcal{D}).$$

The original flag graph is recovered without any alteration. This identification has two important consequences. First, the geodetic construction is not discarded when moving to higher geodesic multiplicities. It remains the foundational structure upon which the new graphs are built. Second, the proof of the higher-$K$ properties does not require a new independent classification of shortest paths for every value of $K$. Once the original geodesic structure is established, the path-lifting theorem determines the multiplicity introduced by the expansion. This is precisely why the BIBD formulation is useful: it identifies the incidence properties responsible for geodesic uniqueness and separates them from the operation responsible for geodesic multiplicity.

### 6.4. A limitation concerning classification

Theorem 4.1 provides a construction of regular $K$-geodetic graphs, but it does not establish that every regular $K$-geodetic graph arises from a symmetric BIBD.

In particular, it does not prove that:

- Every regular trigeodetic graph is a clique expansion of a projective-plane flag graph.
- Every regular $K$-geodetic graph has a BIBD representation.
- The constructed graphs exhaust all possible regular graphs with the same degree and geodesic multiplicity.
- The resulting graphs are distance-regular.

These are distinct classification questions. The appropriate interpretation is that symmetric BIBDs provide a systematic construction framework that generates an infinite family of regular $K$-geodetic graphs. A complete classification would require additional structural arguments demonstrating that no other graph families are possible under specified hypotheses.

### 6.5. Further research directions

The construction suggests several natural extensions.

### Problem 1. Other symmetric designs.

Investigate whether other incidence structures with controlled pairwise intersections can produce geodetic base graphs suitable for clique expansion. The essential condition is not simply the existence of a BIBD. The original incidence-based graph must have a unique geodesic between every pair and must satisfy an appropriate bound on the number of internal vertices in the distinguished point classes.

### Problem 2. Generalized point expansions.

Replace each point by a graph other than a complete graph. The objective would be to determine which replacement graphs preserve distance and permit a prescribed number of shortest-path lifts. Complete graphs are particularly effective because every replacement vertex remains adjacent to all former neighbors of the original point.

### Problem 3. Automorphism groups.

Study the automorphism group of $G_K(\mathcal{D})$ and determine the extent to which the automorphisms of the underlying BIBD extend to automorphisms of the expanded graph. Every automorphism of the BIBD naturally induces an automorphism of the graph by permuting the corresponding point classes and flags. In addition, each expanded point class admits internal permutations of its $K$ vertices. In particular, the direct product of the symmetric groups acting within the point classes is a subgroup of the automorphism group of the expanded graph.

### Problem 4. Connectivity and structural properties.

Investigate vertex-connectivity, edge-connectivity, girth, and other structural properties of the constructed families. These properties are not consequences of the geodesic-lifting theorem and require independent proofs.

### Problem 5. Classification through design parameters.

A particularly interesting question is whether the numerical parameters $(v, k, \lambda, K)$ can be used to identify structural restrictions on other regular $K$-geodetic graphs. Such a program would connect the construction results described in this paper and the results of [2] with the broader classification framework developed in [3].

## 7. Concluding Remarks

This paper has developed a BIBD-based construction of regular $K$-geodetic graphs by extending the point-flag graph associated with symmetric balanced incomplete block designs. The starting point is a symmetric $2 - (v, k, 1)$ BIBD, satisfying $v = b = k^2 - k + 1, r = k$. The original flag graph has vertices corresponding to points and incident point-block flags. Its block-flag incidence classes induce complete graphs of order $k$, while each point is adjacent to the flags corresponding to its incident blocks. The geodetic structure of this graph follows from the fundamental uniqueness properties of the symmetric BIBD. Every pair of points determines a unique block, and every pair of blocks intersects in exactly one point. These incidence properties guarantee that the original flag graph has unique shortest paths and diameter four. The main contribution of the present work is the extension of this construction through a clique-expansion operation. Replacing each point vertex by a complete graph $\mathcal{K}_K$, while retaining its original incidence relationships with the flags, produces a new graph family $G_K(\mathcal{D})$. The principal theorem establishes that these graphs are connected, regular, and have the following parameters:

$$|V(G_K)| = v(k + K), \deg(G_K) = k + K - 1, |E(G_K)| = \frac{v(k+K)(k+K-1)}{2}, \operatorname{diam}(G_K) = 4,$$

$$\mu(G_K) = K.$$

The essential mathematical argument is the geodesic-lifting theorem. It proves that the clique expansion preserves distances between distinct fibers and that the number of shortest paths is determined by the number of internal point vertices on the corresponding original geodesic. Since every original geodesic contains at most one internal point vertex, the expansion introduces at most $K$ shortest paths. Moreover, this bound is attained by considering two flags associated with distinct blocks containing the same point. The resulting construction provides three particularly important cases:

- $K = 1$: the original geodetic flag graph.
- $K = 2$: a regular bigeodetic graph.
- $K = 3$: a regular trigeodetic graph.

The trigeodetic case establishes an infinite family of regular graphs with maximum geodesic multiplicity exactly three. For example, the symmetric BIBD associated with $PG(2,3)$ produces a 6-regular trigeodetic graph with 91 vertices and 273 edges. An important feature of the construction is its generality: the proofs use only the incidence axioms of symmetric BIBDs with $\lambda = 1$. They therefore apply to every finite projective plane, including non-Desarguesian planes.

In conclusion, the results demonstrate that symmetric balanced incomplete block designs provide an effective algebraic foundation for constructing regular graphs with prescribed geodesic multiplicity. The flag graph supplies the geodetic foundation, while the clique-expansion operation provides a systematic mechanism for extending that foundation to bigeodetic and trigeodetic graphs. The construction does not resolve the general classification problem. Rather, it establishes a rigorous family of examples and provides a framework for investigating the relationship between incidence structures, graph regularity, and shortest-path multiplicity. The broader significance is that the design parameter $k$ and the geodesic parameter $K$ can be controlled independently, making symmetric BIBDs a particularly natural setting for further research into the construction and classification of $K$-geodetic graphs.

## Acknowledgments

Portions of this work expand upon previously established results by providing comprehensive re-derivations, illustrative examples, and complete proofs. The author discloses that GPT-6 was used to assist with the proofs of Theorems 3.2 and 4.1; all AI-assisted content has been independently verified by the author for accuracy and rigor.